\documentclass[floats,twocolumn,prl,preprintnumbers,nolongbibliography,10pt]{revtex4-2}
\usepackage{needspace}
\usepackage{placeins} 
\usepackage{amsmath,amssymb,bm,graphicx,booktabs}
\usepackage{xcolor}
\usepackage[caption=false]{subfig}
\usepackage[colorlinks=true,linkcolor=blue,citecolor=blue,urlcolor=blue]{hyperref}

\newcommand{\dd}{\mathrm{d}}
\newcommand{\sectitle}[1]{\par\smallskip\textit{#1}\textemdash\ignorespaces}
\newif\ifauthornotes
\authornotestrue

\begin{document}
\title[]{Search for True Muonium and Precision Study of Muon $g\!-\!2$ at a Dedicated Electron--Positron Collider}
\author{Huai-Cong Hu$^{1,2}$}
\thanks{These authors contributed equally to this work and share first authorship.}
\author{Heng Ma$^{1,2}$}
\thanks{These authors contributed equally to this work and share first authorship.}
\author{Lian-Jie Wu$^{1,2}$}
\thanks{These authors contributed equally to this work and share first authorship.}
\author{Shan Cheng$^{1,2}$}
\author{Ling-Yun Dai$^{1,2}$}
\email{dailingyun@hnu.edu.cn}
\author{Wei-Jun Deng$^{1,2}$}
\author{Zhen Fang$^{1,2}$}
\author{Yu-Xing He$^{1,2}$}
\author{Hao-Yan Jia$^{1,2}$}
\email{haoyanjia@hnu.edu.cn}
\author{Jin-Jing Li$^{1,2}$}
\author{Hao Liu$^{1,2}$}
\author{Ting-Ting Liu$^{1,2}$}
\author{Shuai Liu$^{1,2}$}
\author{Tan Luo$^{1,2}$}
\author{Jian-Ming Shen$^{1,2}$}
\author{Chen-Zhuo Xiao$^{1,2}$}
\author{He-Mei Wang$^{1,2}$}
\author{De-Liang Yao$^{1,2}$}
\author{Jie-Sheng Yu$^{1,2}$}
\email{yujiesheng@hnu.edu.cn}
\author{Jin-Qing Yu$^{1,2}$}
\email{jinqing.yu@hnu.edu.cn}
\author{Shu-Lei Zhang$^{1,2}$}
\email{zhangshulei@hnu.edu.cn}
\author{Yuan Zhang$^{3}$}
\author{Yi Zheng$^{1,2}$}
\author{Yi Zhong$^{1,2}$}
\affiliation{$^{1}$School of Physics and Electronics, Hunan University, Changsha 410082, China}
\affiliation{$^{2}$Hunan Provincial Key Laboratory of High-Energy Scale Physics and Applications,
Hunan University, Changsha 410082, China}
\affiliation{$^{3}$Institute of High Energy Physics, Chinese Academy of Sciences, Beijing 100049, China}

\date{\today}

\begin{abstract}
True muonium and the muon anomalous magnetic moment are among the most promising topics in muon physics.
We propose a dedicated $e^+e^-$ collider to study both of them simultaneously at its two interaction points.
Including initial-state radiation, beam energy spread, and angular divergence, we find that the visible $1^3S_1$ state cross section peaks at a nominal center-of-mass energy 23~keV above the $\mu^+\mu^-$ threshold for a beam energy of 512~MeV.
At the design luminosity of $1.33\times10^{32}~\mathrm{cm}^{-2}\mathrm{s}^{-1}$, we predict 73 visible $1^3S_1$ state decays per hour.
Simulations of an hourglass-shaped gas-pixel detector yield a longitudinal vertex resolution well below the 2.55~mm mean decay length.
Restricting the azimuthal acceptance to two opposite $90^\circ$ sectors suppresses the Bhabha background.
We also study spectroscopic signatures of light scalars and axionlike particles in leptonic atoms and assess the precision of an $e^+e^-\to\pi^+\pi^-$ scan.

\end{abstract}

\maketitle

\sectitle{Introduction}
Precision muon studies probe possible new interactions of second-generation leptons. 
True muonium (TM), the $\mu^+\mu^-$ atom, is free of nuclear structure uncertainties and has a Bohr radius about $1/207$ of that of positronium (Ps)~\cite{Brodsky:2009gx,Lamm:2017ioi}.
This compactness enhances the sensitivity of TM transitions to short-range forces. Comparisons with bound-state quantum electrodynamics (QED) predictions could thus probe light scalars or axionlike particles (ALPs)~\cite{Karshenboim:2005iy,Lamm:2015lia,Adkins:2022omi}. 
QED predicts both atoms, yet more than seven decades after the discovery of Ps in 1951~\footnote{M.~Deutsch, \href{https://doi.org/10.1103/PhysRev.82.455}{Phys.\ Rev.\ \textbf{82}, 455 (1951)}.}, TM remains unobserved~\cite{Schulthess:2026tm}.
For free muons, the anomalous magnetic moment $a_\mu=(g_\mu-2)/2$ provides a complementary test whose sensitivity is limited by the uncertainty in hadronic vacuum polarization (HVP)~\cite{Muong-2:2025xyk,Aliberti:2025beg}.
For $0.60<\sqrt{s}<0.88$~GeV, the data-driven estimates of the leading-order two-pion contribution to $a_\mu$ from CMD-3~\cite{CMD-3:2023alj} and the combined KLOE data~\footnote{A.~Anastasi \textit{et al.} (KLOE-2 Collaboration), \href{https://doi.org/10.1007/JHEP03(2018)173}{J. High Energy Phys. \textbf{03} (2018) 173}.} differ by $5.1\sigma$ if the quoted uncertainties are treated as uncorrelated.
Resolving this discrepancy calls for an independent sub-percent measurement of the $e^+e^-\to\pi^+\pi^-$ cross section across the $\rho$ resonance.

We propose the Subatomic Particle Experimental Facility (SPEF) as a dedicated high-luminosity $e^+e^-$ collider with two interaction points that combines both of the above studies. 
At the first interaction point (IP1), we propose a large crossing angle with 512.022~MeV beams, guided by dedicated theoretical studies near threshold. This yields copious TM production with a substantial laboratory boost~\cite{Brodsky:2009gx,Bogomyagkov:2018lsu,Fox:2021mdn}.
Even the short-lived $1\,{}^3S_1$ state travels 2.55~mm on average. 
An azimuthal coverage of $\varphi\in[45^\circ,135^\circ]\cup[225^\circ,315^\circ]$ would suppress the prompt Bhabha background and facilitate reconstruction of the displaced TM decay vertex with a gas-pixel detector. 
This strategy refines searches for TM at conventional crossing angles~\cite{Gargiulo:2023tci} and proposals based on fixed targets, meson decays, or photon fusion~\cite{Banburski:2012tk,Schulthess:2026tm,CidVidal:2019qub,Ginzburg:1998df,Ji:2018dwx}.

At the second interaction point (IP2), nearly head-on collisions would permit a direct energy scan in a separate run.
SPEF is designed for 100 colliding bunch pairs  
and a positron beam current of 2.10~A to support high-statistics measurements at individual scan points.
By varying the beam energy, SPEF could concentrate integrated luminosity where the data disagree most and test the $\rho$ line shape independently of the radiative-return method used by KLOE~\cite{KLOE:2008fmq},  BABAR~\cite{BaBar:2012bdw}, and BESIII~\cite{BESIII:2015equ}, with a median relative statistical uncertainty per scan point of $0.028\%$ from 700 to 850~MeV.

In this Letter, the proposed SPEF provides a preliminary conceptual design for an unconventional $e^+e^-$ collider and gas-pixel based detector. This facility can simultaneously achieve the first observation of true muonium and a precise measurement of the HVP contribution to the muon $g\!-\!2$, and supply opportunities for new physics beyond the Standard Model (BSM). 

\sectitle{TM production around $\mu^+\mu^-$ threshold}
At SPEF, the central beam energy is
$E_b=512.022~\mathrm{MeV}$ with single-beam root mean square (RMS) spread  $\sigma_E=0.279~\mathrm{MeV}$, and the angle between the two beams is defined as $2\Theta=2\times11.91^\circ$, with the  
horizontal/vertical RMS angular spreads $\sigma_{x'}=0.0306^\circ$/$\sigma_{y'}=0.0374^\circ$. 
The energy spread and horizontal angle divergence yield center-of-mass energy spreads of $81.4$ and $377.9~\mathrm{keV}$, respectively,
giving a total of $386.5~\mathrm{keV}$ in quadrature.
We therefore set the center-of-mass (c.m.) energy $E_{\mathrm{c.m.}}$ $24.16~\mathrm{keV}$ above the TM ground-state mass $M_{1S}=211.315~\mathrm{MeV}$, i.e., $22.75~\mathrm{keV}$ above the threshold $2m_\mu=211.317~\mathrm{MeV}$~\cite{ParticleDataGroup:2024cfk}, to maximize TM production.
The invariant mass squared is
\begin{equation}
s=(p_++p_-)^2=4\left(E_b^2\sin^2\Theta+m_e^2\cos^2\Theta\right).
 \label{eq:s}
\end{equation}
$p_{\pm}$ is the incoming momentum of $e^{\pm}$, and $m_e$ the electron mass.
It makes the largest TM production and the c.m. system boost in the $z$-direction 
($\vec{p}^+ + \vec{p}^-$), with the speed $\beta_{\rm cm}=0.9785$ and Lorentz factor
$\gamma_{\rm cm}=2E_b/\sqrt{s}\simeq4.845$, resulting in a millimeter-scale TM decay length and relaxing the vertex-precision requirement.
One can calculate the scattering in the head-on $e^+e^-$ c.m. frame, then boost the events to the laboratory one.
The physical event count is frame independent.

A single virtual photon forms $n\,{}^3S_1$ (nS) states with
$J^{PC}=1^{--}$, where $n$ is the principal quantum number. The other states, e.g. $n^1S_0$, can be produced via two virtual photons, but the cross section is suppressed by $\alpha^2$, with $\alpha$ the fine-structure constant. 
Near an isolated resonance, the unpolarized
visible cross section of $ee\to n\,{}^3S_1 \to ee(\gamma) $ can be written as
\begin{equation}
 \sigma_{{\rm vis},nS}(s)=\frac{3\pi}{M_{nS}^2}
 \frac{\Gamma_{{\rm in},nS}^{\rm hard}
       \Gamma_{{\rm vis},nS}}
 {(\sqrt{s}-M_{nS})^2+\Gamma_{{\rm tot},nS}^2/4}.
 \label{eq:bw}
\end{equation}
Here, 
the prefactor includes the spin-one formation factor and initial 
spin average, with $m_e$ ignored. 
Here, $\Gamma_{{\rm in},nS}^{\rm hard}$ denotes the electronic
width without ISR effect,
$\Gamma_{{\rm vis},nS}$ the inclusive $e^+e^-(\gamma)$ decay
width, and $\Gamma_{{\rm tot},nS}$ the total decay width.
The ratios
$(\Gamma_{{\rm in},nS}^{\rm hard},\Gamma_{{\rm vis},nS},
\Gamma_{{\rm tot},nS})/\Gamma_{ee,nS}^{(0)}$, where $\Gamma_{ee,nS}^{(0)}$ is the tree-level electronic width, are 
$(1.00426,1.00600,1.00869)$ for $1S$ and
$(1.00393,1.00567,1.00836)$ for $2S$ states~\cite{Jentschura:1997tv}.

\begin{figure}[t]
 \centering
 \includegraphics[width=\columnwidth]{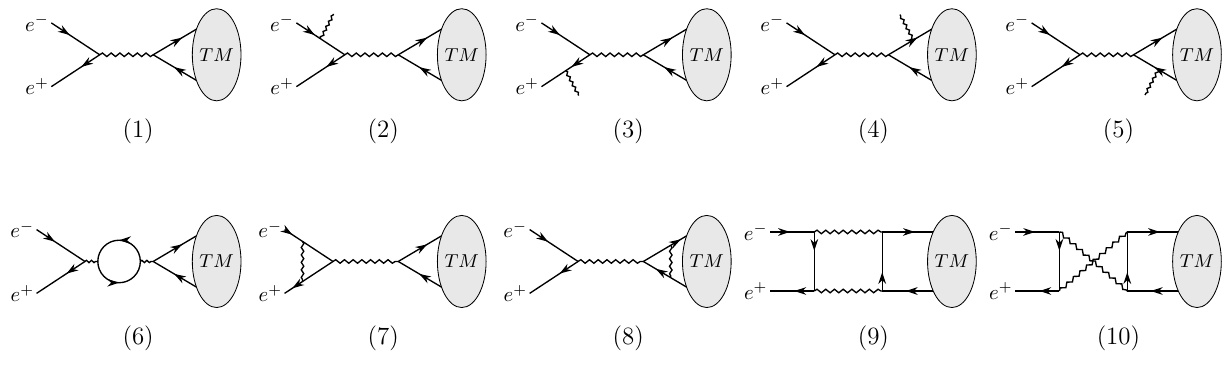}
 \caption{Representative QED diagrams for $e^+e^-\to\mathrm{TM}$: Born (1), ISR from the incoming legs (2,3), final-state radiation from the $\mu^\pm$ legs (4,5), vacuum polarization (6), vertex corrections (7,8), and box diagrams (9,10).}
 \label{fig:qed}
\end{figure}

The collision RMS energy spread is much larger than the widths of the TM states, which should be considered in evaluating observables. 
Initial-state radiation (ISR) cannot be neglected in Bhabha scattering. For near-threshold TM formation, hard photon emission is neglected as it lowers the collision energy below the resonance, while soft photon emission is included through the ISR radiator.
The soft-photon contribution from the muons is suppressed by their small velocities in the muon-pair rest frame, where the amplitudes of the $\mu^\pm$ cancel each other. In the soft-photon limit this corresponds to the cancellation of diagrams (4) and (5) in Fig.~\ref{fig:qed}, and the same cancellation holds for the associated multiple-soft-photon emissions from the two final-state legs.  
As an example, ISR reduces the beam-averaged $1S$ visible cross section by $21.5\%$.
The final observable cross section can be given as:
\begin{equation}
 \overline{\sigma}_{{\rm vis},nS}(s)\!=\!
 \int\!\dd\Pi_b\,\rho_b(\Pi_b)\!
 \int_0^1\!\dd\xi\,F_{\rm ISR}(\xi;s)\,
 \sigma_{{\rm vis},nS}\!(\xi s).
 \label{eq:convolution}
\end{equation}
Here, $\Pi_b$ denotes the RMS energy spreads and four angular divergences for the two
beams.
$\xi=s'/s$, and $s'$ is the invariant mass squared after ISR.
The beam distributions are modeled as Gaussian and the Poisson soft-ISR radiator is adopted, 
\begin{equation}
 F_{\rm ISR}(\xi;s)=
 \frac{\eta e^{\delta_{\rm fix}-\gamma_E\eta}}
 {\Gamma(1+\eta)}(1-\xi)^{\eta-1},
 \label{eq:isr-radiator}
\end{equation}
where $\eta=(2\alpha/\pi)[\ln(s/m_e^2)-1]$,
$\delta_{\rm fix}=3\eta/4+
(\alpha/\pi)(\pi^2/3-1/2)$ accounts for the
finite soft-virtual correction, and $\gamma_E$
is the Euler--Mascheroni constant.
For the present SPEF design, 
the beam-averaged $1S$ and $2S$ visible cross sections including the ISR effect are
\begin{eqnarray}
 \overline{\sigma}\!_{{\rm vis},1\!S}
    \!=\!153.07\!\pm\!0.03\mathrm{pb}, \;
 \overline{\sigma}\!_{{\rm vis},2\!S}
    \!=\!19.113\!\pm\!0.007\mathrm{pb},
 \label{eq:working-point-rate}
\end{eqnarray}
This yields 73/9 visible $1S$/$2S$  
decays per hour.

\begin{figure}[htb]
 \centering \includegraphics[width=0.48\textwidth]{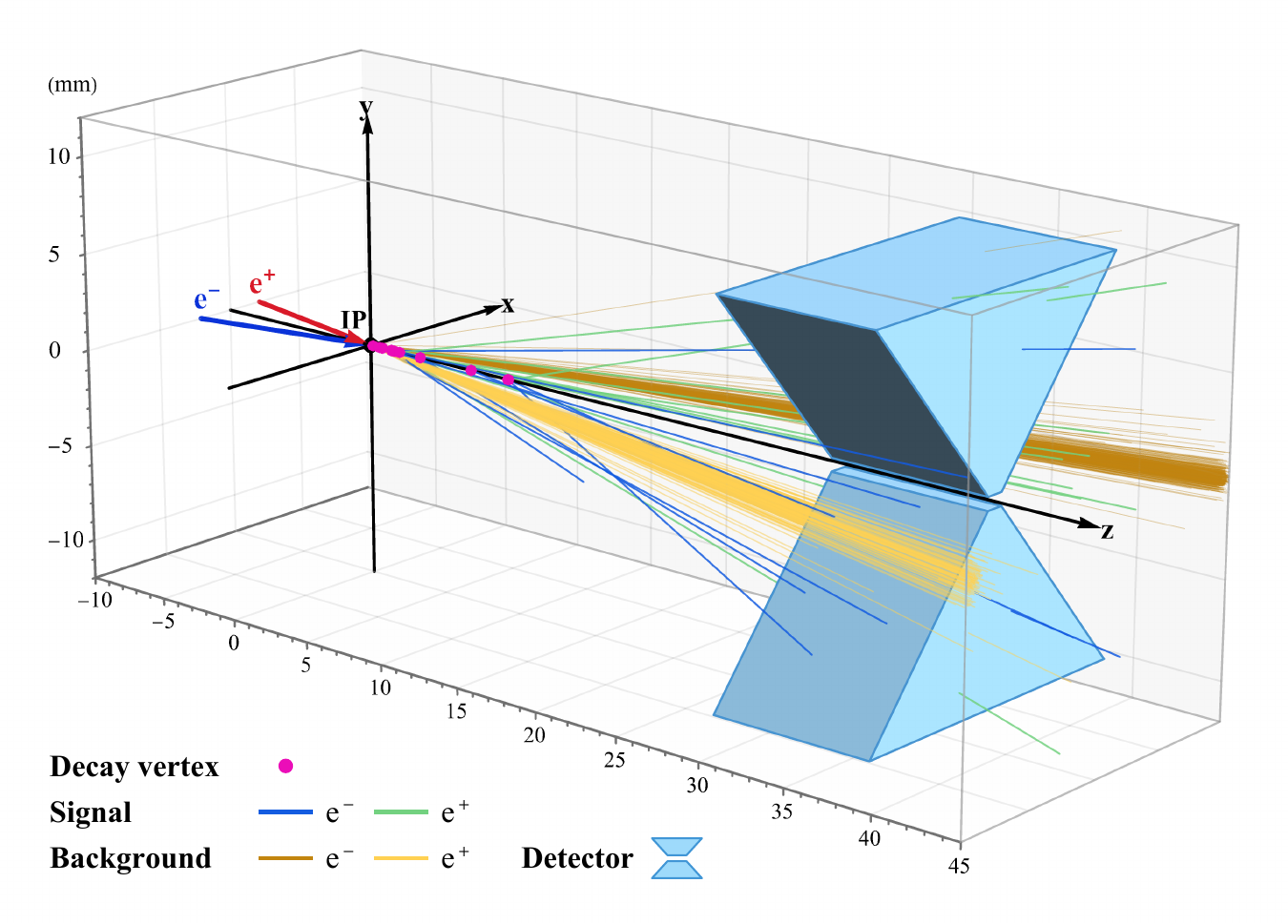}
 \caption{Illustrative particle tracks for SPEF in the laboratory frame. The detector outline is schematic.}
 \label{fig:track}
\end{figure}

In Fig.~\ref{fig:track}, 
the illustration of the incident ($e^\pm$) and emitted (${\rm TM}\to ee(\gamma)$ signals and Bhabha backgrounds) rays for the SPEF is given.  
The $x$ axis is along the collision direction in the c.m. frame.
As shown in Fig.~\ref{fig:track},
the TM decay vertices  are displaced from the interaction point (IP), motivating a displaced-vertex search.

\sectitle{Properties of signals and backgrounds}
Including soft and virtual
radiative corrections, the unresolved two-body decay in the TM rest frame 
is modeled by
\begin{align}\label{eq:dGdtheta}
    \frac{\dd\Gamma_{\rm V+S,nS}}{\dd\tilde{\Omega}}
    =\frac{3}{16\pi}
    \left(\Gamma_{\rm vis,nS}
    -\Gamma_{ee\gamma,nS}^{\rm hard}\right)
    (1+\cos^2\tilde{\theta}),
\end{align}
where $\tilde{\theta}$ is the angle between the outgoing electron
momentum and the $x'$ axis, which passes through the TM decay vertex and is parallel to the $x$ axis.
Since we focus on the two-body decay kinematics which are sampled in the TM rest frame, 
the hard-photon contribution ${\rm TM}\to e^+e^-\gamma$ ($\Gamma_{ee\gamma,nS}^{\rm hard}$, three-body decay) is subtracted. 
The three-body decay is directly calculated from tree diagrams and sampled using Monte Carlo simulation, through the probability
$P_{ee\gamma,nS}=
\Gamma_{ee\gamma,nS}^{\rm hard}/\Gamma_{\rm vis,nS}$, with $\tilde{E}_\gamma\geq \tilde{E}_{\gamma,\min}=1~{\rm MeV}$.

For an approximately fixed boost (with TM speed $\tilde{\beta}\simeq 0.9785$), the probability  density distribution of the TM with the decay distance $\tilde{z}$ follows
\begin{equation}
 \frac{\dd P_{nS}}{\dd \tilde{z}}=\frac{1}{\lambda_{nS}}e^{-\tilde{z}/\lambda_{nS}},
 \qquad \lambda_{nS}=\frac{\tilde{\beta}\tilde{\gamma}\hbar c}
 {\Gamma_{{\rm tot},nS}},
 \label{eq:decay-length}
\end{equation}
where $\tilde{\beta}$ and $\tilde{\gamma}$
 are the TM velocity and Lorentz factor.
For $1S$ and $2S$ at SPEF, their lifetimes are $\tau_{1S}=1.79~\mathrm{ps}$ and $\tau_{2S}=14.33~\mathrm{ps}$, and the mean flight lengths are 
$\lambda_{1S}=\tilde{\beta}\tilde{\gamma} c\tau_{1S}\simeq2.55~\mathrm{mm}$ and $\lambda_{2S}=20.37~\mathrm{mm}$, respectively.
\begin{figure}[tb]
\includegraphics[width=0.75\columnwidth, height=0.4\textheight]{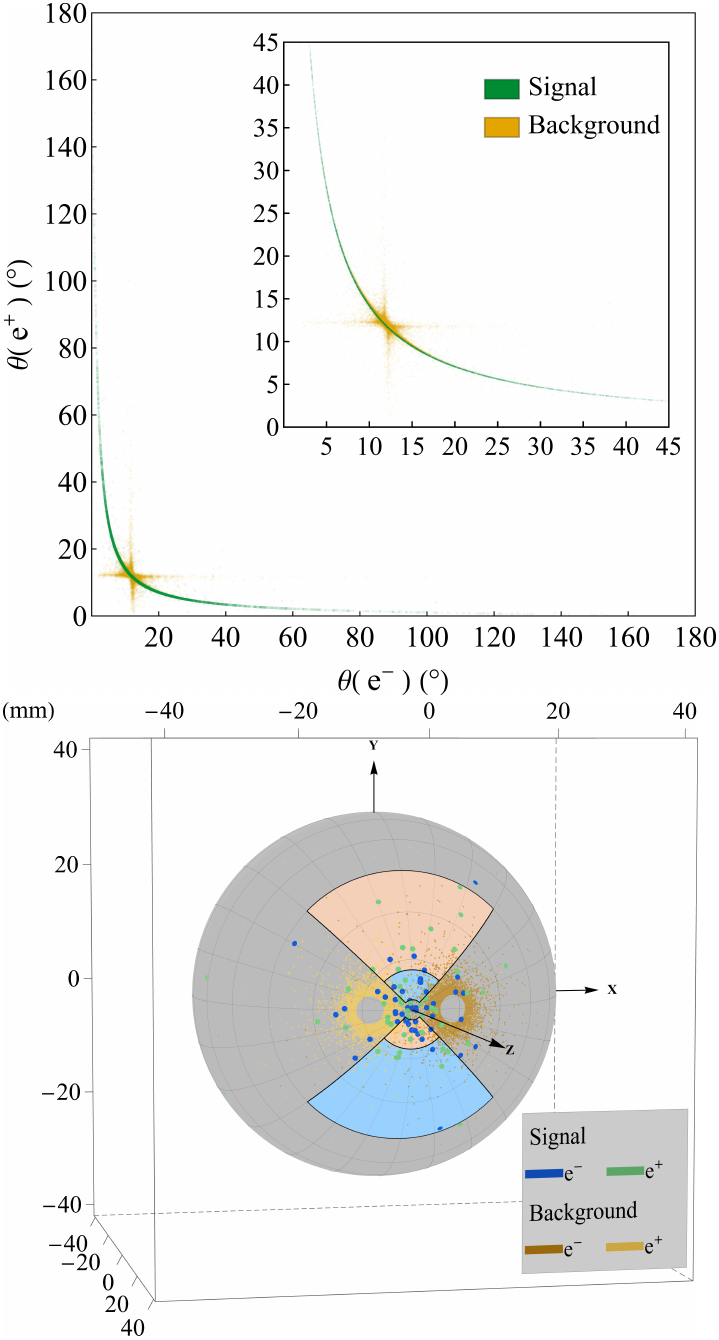}
    \caption{Simulated laboratory-frame distributions of TM signals
    and Bhabha backgrounds, including radiative events.
  Top: Correlations between $e^+$ and $e^-$ polar angles.
   Bottom:  Hit positions on an IP-centered sphere of radius
    $30\,\mathrm{mm}$. The two small gray (empty) circles represent the beam pipes.  
    }
    \label{fig:kinematics}
\end{figure}

For the two-body decay ${\rm TM}\to e^+e^-$,
neglecting the electron mass, the Lorentz boost along
the $+z$ axis gives
\begin{equation}
 \tan\frac{\theta_1}{2}\tan\frac{\theta_2}{2}
 \simeq\frac{1-\tilde{\beta}}{1+\tilde{\beta}},
 \label{eq:angular-correlation}
\end{equation}
where $\theta_1$ and $\theta_2$ are the laboratory-frame
polar angles of the outgoing electron and positron,
respectively.
This relation explains the narrow signal band in the
upper panel of Fig.~\ref{fig:kinematics}.

To avoid the regions with the largest Bhabha background
in Fig.~\ref{fig:kinematics}, we choose
$3^\circ\leq\vartheta\leq45^\circ$ and
$\varphi\in[45^\circ,135^\circ]\cup[225^\circ,315^\circ]$,
where $\vartheta$ and $\varphi$ are the IP-centered
polar and azimuthal angles of the hit positions.
Together with the common event preselection, these cuts
retain $33.55\%$ of the generated signal and yield a
background-to-signal ratio of $B/S\simeq1.78\times10^5$.
At the design luminosity of SPEF,
the accepted signal and background rates are approximately $7.9\times10^{-3}~\mathrm{s}^{-1}$ and $1.4\times10^3~\mathrm{s}^{-1}$, respectively, both well below the detector's rate capability.
See the beige and cyan regions in  Fig.~\ref{fig:kinematics}.

\begin{figure}[htb]
 \centering
 \includegraphics[width=0.42\textwidth]{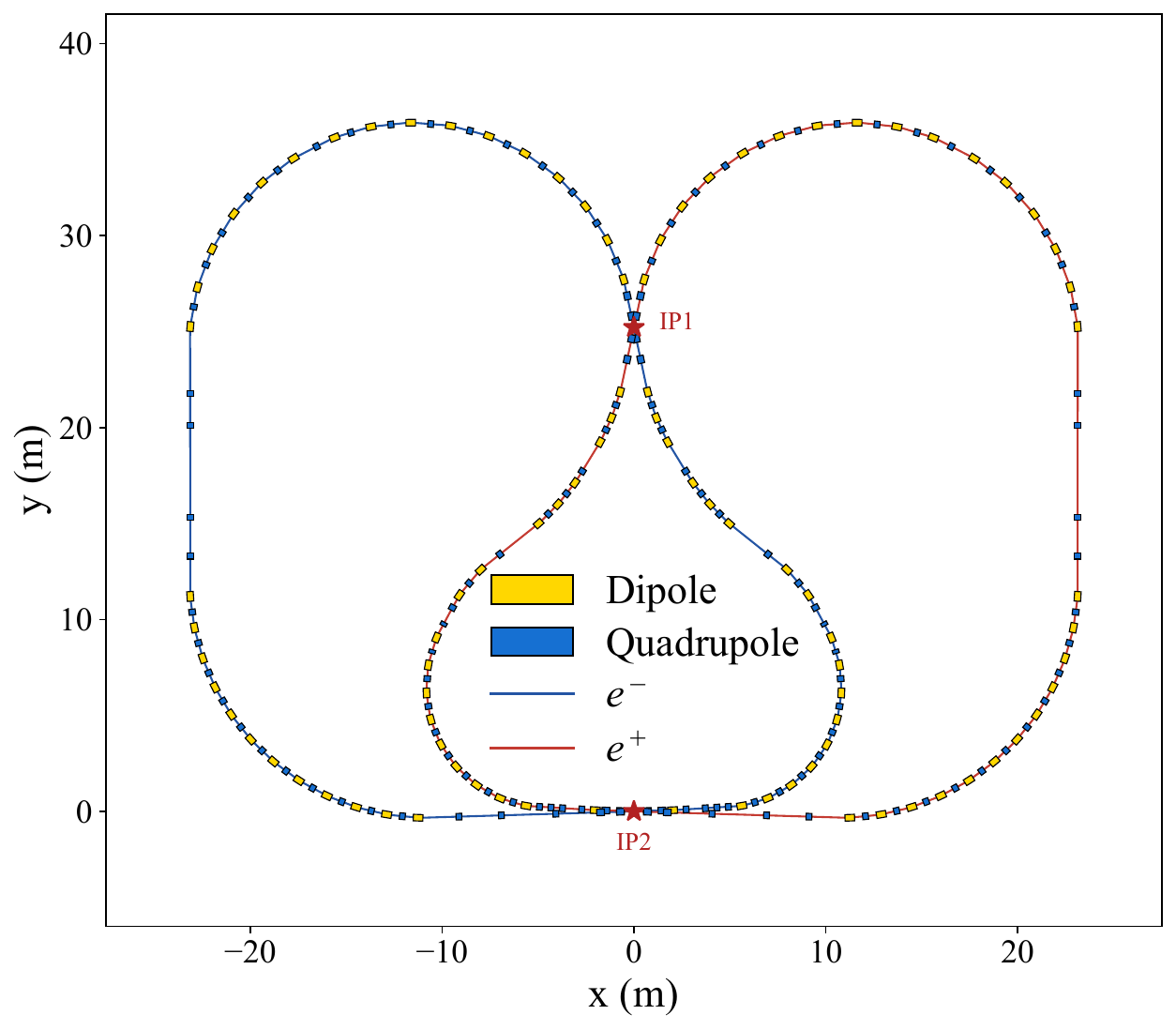}
 \caption{Layout of the SPEF double-ring collider.
IP1 and IP2 denote the two interaction points.}
 \label{fig:lattice}
\end{figure}

\sectitle{Collider design}
To achieve high luminosity, SPEF employs 
flat beams, strong vertical focusing, and large-Piwinski-angle 
collisions~\cite{Raimondi:2007,Bogomyagkov:2018lsu,Fu:2022mtu}. 
The half crossing angles are $78.09^\circ$ ($\pi/2-\Theta$) at IP1 and $1.72^\circ$ at IP2. 
IP1 is optimized for TM production, while IP2 is dedicated to high-luminosity physics. 
See Fig.~\ref{fig:lattice}.
Each storage ring  
has a circumference of 114.6~m and supports multibunch operation. 
The lattice incorporates FODO-like arcs and 
the low-dispersion straights that accommodate the interaction regions, the radio-frequency (RF) system, injection, and beam diagnostics.

\begin{table}[htb]
\centering
\begin{ruledtabular}
\resizebox{\columnwidth}{!}{%
\begin{tabular}{lclc}
Parameter & Value & Parameter & Value\\
\hline
Beam energy (MeV)
& 512
& $\beta_x^*/\beta_y^*$ (mm)
& 500/1\\

IP1 half angle ($^\circ$)
& 78.09
& $\epsilon_x$ (nm)
& 142.2\\

IP2 half angle (mrad)
& 30
& $\epsilon_y$ (nm)
& 0.427\\

Circumference (m)
& 114.6
& $\sigma_E/E_b$ ($10^{-4}$)
& 5.447\\

Particles/bunch ($10^{10}$)
& 5.0
& $\sigma_z$ (mm)
& 10.311\\

Colliding bunch pairs
& 100
& $\sigma_{x'}$ (mrad)
& 0.533\\

Beam current (A)
& 2.096
& $\sigma_x$ ($\mu$m)
& 266.6\\

RF frequency (MHz)
& 499.654
& $\sigma_y$ ($\mu$m)
& 0.653\\

RF voltage (kV)
& 500
& $H_{\rm HG}$ (IP1/IP2)
& 0.814/0.392\\

Harmonic number
& 191
& $\mathcal{L}^{\rm IP1}$ ($10^{32}$)
& 1.33\\

Coupling ratio (\%)
& 0.3
& $\mathcal{L}^{\rm IP2}$ ($10^{33}$)
& 7.64\\
\end{tabular}%
}
\end{ruledtabular}
\caption{Design parameters for SPEF. Emittance $\epsilon_x$, energy spread $\sigma_E$, bunch length $\sigma_z$, and beam size $\sigma_x$-$\sigma_y$ include intrabeam scattering. 
$\mathcal{L}^{\rm IP1,2}$ are design peak luminosities for 100 colliding bunch pairs.
}
\label{Tab:acc}
\end{table}
The design parameters are given in Table~\ref{Tab:acc}.
The equilibrium beam parameters are from the Strategic Accelerator Design (SAD) software \cite{SAD}, 
including beam-quality degradation induced by intrabeam scattering. 
Including both crossing-angle and hourglass effects~\cite{Herr:2006Luminosity}, with the hourglass reduction factors of 0.814 and 0.392 at IP1 and IP2, the estimated peak luminosities are 
 $1.33\times10^{32}\,\mathrm{cm}^{-2}\mathrm{s}^{-1}$  at IP1 and $7.64\times10^{33}\,\mathrm{cm}^{-2}\mathrm{s}^{-1}$
at IP2. 

\sectitle{Detector simulation}
The vertex-detector concept is based on low-cost gas microchannel plates (GMCPs) with Topmetal pixel readout~\cite{Bellazzini:2005ay,Yi:2026fmf}, retaining the 83-$\mu$m pitch and a 40/60 He/dimethyl ether mixture at 0.8~atm while adapting the geometry to SPEF. Its layout consists of two trapezoidal modules spanning $z=30$--$73$~mm, with heights $|y|=1.6$ and 30~mm, and 83$\times$45-mm readout envelopes housing 13$\times$7 ASICs per module (72$\times$72 active pixels). See Fig.~\ref{fig:track}. This preserves the $3^\circ$--$45^\circ$ polar acceptance. The required Be-tube thickness is within the reported manufacturing capability~\cite{CEPCStudyGroup:2025kmw}, and thin detector windows have established precedents~\cite{Baldini:2021pku,He:2023voo}.

The simulation is performed with Geant4~\cite{GEANT4:2002zbu}, using EM option~4 and the PAI gas-ionization model with a 20-$\mu$m maximum gas step, a 5-$\mu$m production cut, and full transport of ionization, multiple and single scattering, bremsstrahlung, secondary particles, and photon interactions. Signal formation is then described by a separate digitization stage using Star-XP parameters~\cite{Yi:2024starxp}, including 84 and 177~$\mu$m/$\sqrt{\mathrm{cm}}$ drift and induction diffusion, 0.96 hole-entry probability, $10^4$ GMCP gain, 0.26 bottom-surface loss, 0.11 collection efficiency, 50-$\mu$m hole sampling, Polya gain fluctuations with shape 0.5, 13.9-electron noise, and a 70-electron threshold, together with $W=28$~eV and stochastic energy-loss rounding. 

\begin{figure}[htb]
 \centering
 \includegraphics[width=\columnwidth]{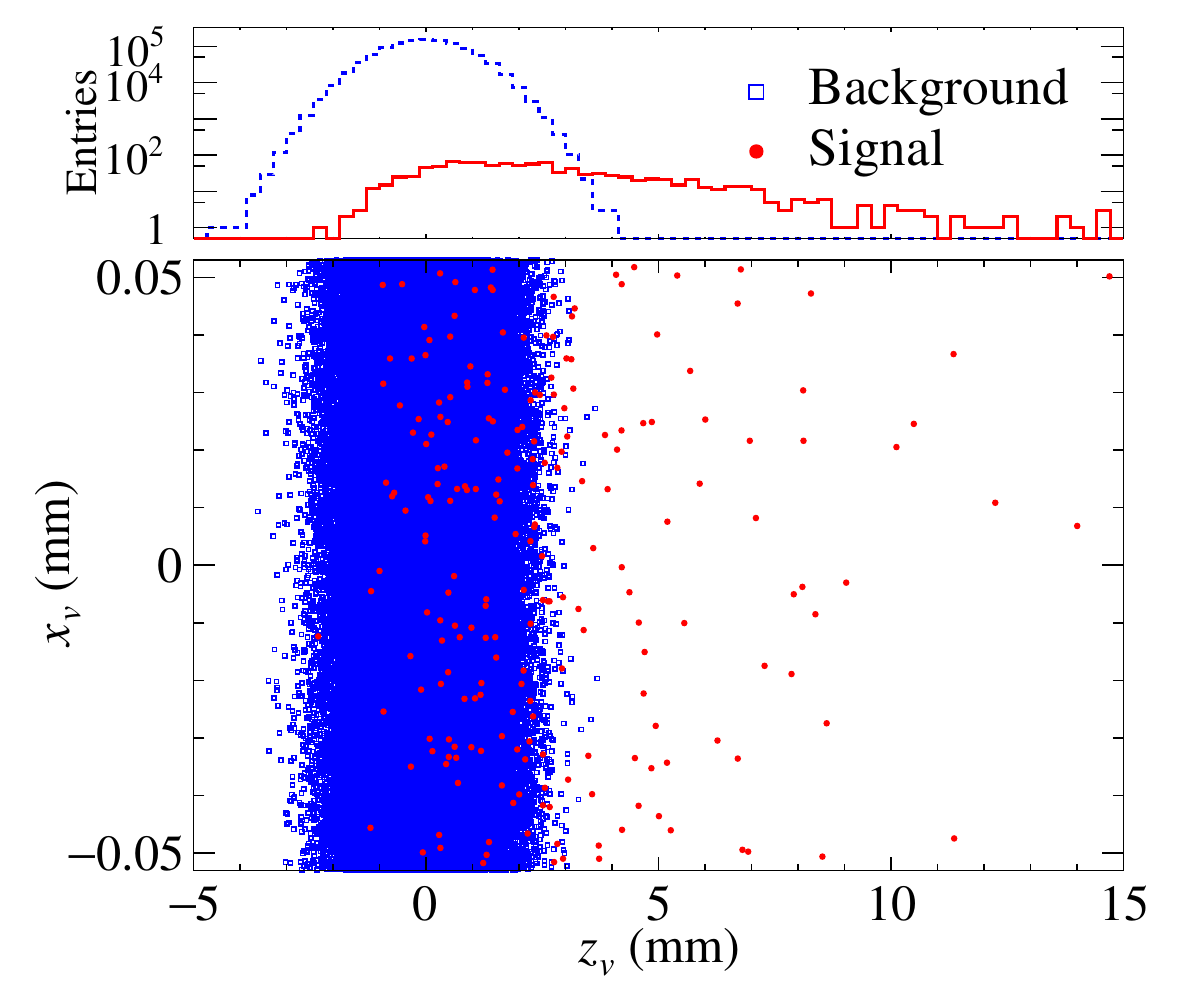}
 \caption{Reconstructed vertex positions $(z_v,x_v)$ in the $x$--$z$ plane. Blue open squares
represent Bhabha scattering events, while red points represent TM decays. The upper panel shows the corresponding $z_v$ distributions on a logarithmic scale.}
 \label{fig:vertex}
\end{figure}
A Gaussian collision point with RMS widths $(0.193,0.000462 ,0.786)$~mm
in $(x,y,z)$ precedes the decay displacement. Finally, separate-module charge centroids are reconstructed with zero-field straight-line fits 
and applied to a physical-lifetime 1S sample with 10,000 unresolved two-body decays and a Bhabha sample with 20,000,000 events.
See Fig.~\ref{fig:vertex}. 

After event selection, the longitudinal vertex resolution is $R_z=(815.2\pm0.5)$~$\mu$m, incorporating the luminous-region RMS of 786~$\mu$m and the intrinsic detector resolution of $(216.9\pm0.2)$~$\mu$m. The reconstruction efficiencies for 1S decays and Bhabha events are $(10.66\pm0.33)\%$ and $(5.610\pm0.005)\%$, respectively.

The expected reconstructed TM signal rate is 2.57 events per hour, which decreases to 0.44 events per hour when requiring $z_v>5$~mm, with a corresponding signal efficiency of $(1.81\pm0.13)\%$. No Bhabha events survive this requirement in a simulated sample of 20,000,000 events, yielding a background rate upper limit of 0.755 events per hour at the 95\% confidence level, based on Poisson statistics. Using this upper limit, the expected Asimov significance $Z_A=\sqrt{2[(S+B)\ln(1+S/B)-S]}$ reaches $5\sigma$ after approximately 5 days of data taking.
At present, the sensitivity is limited mainly by the longitudinal spread of the luminous region, which dominates the vertex resolution and necessitates the tight $z_v$ requirement.

\sectitle{Further physics opportunities}
At IP1, the high yield of boosted TM motivates studies of the transitions to search for physics BSM.
\begin{figure}[t]
\centering
\includegraphics[width=\columnwidth]{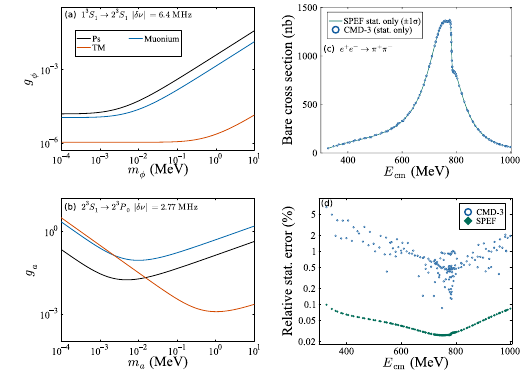}
\caption{(a,b) Comparison of the sensitivities of positronium, muonium, TM, and the muon $g-2$ to scalar and ALP couplings. (c) Bare $e^+e^-\to\pi^+\pi^-$ cross section, with the projected $1\sigma$ statistical uncertainty at SPEF (shaded band) and CMD-3 data~\cite{CMD-3:2023alj}. (d) Relative statistical uncertainties at SPEF and CMD-3.}
\label{fig:new-particle}
\end{figure}
We compare the light scalar and ALP parameters (coupling and mass) required to produce the same frequency shift in Ps~\cite{Adkins:2022omi}, muonium and TM for $1^3S_1\to 2^3S_1$ and $2^3S_1\to 2^3P_0$ transitions. 
Notice that we assume lepton universality with $g_{\phi e}=g_{\phi\mu}=g_\phi$ and $g_{ae}=g_{a\mu}=g_a$.
As can be seen, TM is more sensitive to BSM than Ps and muonium in $1^3S_1\to 2^3S_1$. In $2^3S_1\to 2^3P_0$, TM is still better than Ps and muonium in the range of $m_a\in (0.01,10)$~MeV.

It is well known that HVP dominates the uncertainty in the Standard Model prediction of $g\!-\!2$~\cite{Aliberti:2025beg}. At IP2, we can measure the $e^+e^-\to\pi^+\pi^-$ cross section, which dominates the HVP uncertainty. The relative uncertainty is evaluated by
\begin{equation} \left[\frac{\Delta\sigma_{\pi\pi}(E_{\mathrm{cm},i})}{\sigma_{\pi\pi}(E_{\mathrm{cm},i})}\right]^2 =\frac{1}{N_{i}^{\pi\pi}}+\frac{1}{N_{i}^{ee}}+\sum_j r_j^2 , \label{eq:ip1} 
\end{equation} 
where $E_{\mathrm{cm},i}$ is the energy of the 172 CMD-3 data points~\cite{CMD-3:2023alj}, $N_i^{ee,\pi\pi}$ is the number of events in the corresponding final state, estimated as $N_i=\mathcal L_{\mathrm{int}}\varepsilon_i\sigma_i^{\mathrm{vis}}$, and $r_j$ is an uncorrelated, currently unknown systematic uncertainty. The efficiencies $\varepsilon_i$ follow CMD-3~\cite{CMD-3:2023alj,Arbuzov:2005pt}, with 88\% and 87\% selection efficiencies for the $e^+e^-$ and $\pi^+\pi^-$ final states, respectively. 

To illustrate the expected precision, we take a sample of $38.16~\mathrm{pb}^{-1}$ per energy point, corresponding to roughly 26 days of SPEF data collection.
The $e^+e^-\to\pi^+\pi^-$ cross section is calculated as in Refs.~\cite{Qin:2020udp,Wang:2023njt}, with parameters refitted to the CMD-3 data [Fig.~\ref{fig:new-particle}(c)], and Fig.~\ref{fig:new-particle}(d) compares the statistical uncertainties for SPEF and CMD-3. The averages are $0.028\%$ and $0.039\%$ in the $700$--$850~\mathrm{MeV}$ ($\rho$--$\omega$ resonances) and $300$--$1000~\mathrm{MeV}$ regions, respectively, versus $0.507\%$ and $0.922\%$ for CMD-3. Such precision could reduce the statistical uncertainty in the two-pion contribution to HVP by an order of magnitude and provide a decisive resolution of the tension between data-driven and lattice QCD results~\cite{Aliberti:2025beg}.

\sectitle{Outlook}
SPEF opens a storage-ring route to precision studies of TM and of the HVP contribution to muon $g-2$. Its large-crossing-angle double-ring design enables resonant TM production near the $\mu^+\mu^-$ threshold, yielding about 73 visible $1^3S_1$ decays per hour at the design luminosity and a mean decay length of 2.55~mm. An economical hourglass-shaped gas-pixel vertex detector with an intrinsic resolution of 0.217~mm and 10.66\% efficiency would enable a displaced-vertex search for TM while suppressing the dominant Bhabha background. The same platform offers broad physics reach: TM transitions provide stronger sensitivity to light scalars and ALPs than positronium and muonium, while the statistical uncertainties of the two-pion cross-section measurement at IP2 can be reduced by about 20 times relative to CMD-3, promising a corresponding optimal reduction in the HVP uncertainty for muon $g\!-\!2$. These results establish SPEF as a versatile facility for precision low-energy particle physics.

\sectitle{Acknowledgments}
We thank Yuanning Gao, Haibo Li, Jin Li, Zhengguo Zhao, Hanqing Zheng, Yangheng Zheng, and Bingsong Zou for valuable discussions.
This work is supported by the National Natural Science Foundation of
China (NSFC) under Grants No.~12322502,  No.~12335002, and No.~12675101, by the Hunan Province Major Basic Research Projects under Grant No.~2026JC0006, by
the Hunan Provincial Natural Science Foundation under Grant
No.~2024JJ3004 and No.~2026JJ20021, and by the Fundamental Research Funds for the Central Universities. AI assisted with literature searches, calculation checks
and paper editing. The authors take full responsibility for this work.


\bibliography{ref}

\end{document}